# Flicker Spectroscopy of Soft Biopolymer Assemblies by Liquid Transmission Electron Microscopy

*Nisha Pawar[1], Zahra Saeidikia[1,2,3], Juan Escudero González[1,3], Peifeng Xu[4], Michele Vendruscolo[4], Giuseppe Battaglia[1,5], and Lorena Ruiz-Pérez[1,3,6*]*

[1] Institute for Bioengineering of Catalunya, IBEC, Barcelona, Spain

[2] Department of Biomedical Sciences, Faculty of Medicine and Health Sciences, University of Barcelona, Barcelona, Spain

[3] Department of Applied Physics, Faculty of Physics, University of Barcelona, Barcelona, Spain

[4] Centre for Misfolding Diseases, Yusuf Hamied Department of Chemistry, University of Cambridge, Cambridge, United Kingdom

[5] Catalan Institution of Research and Advanced Studies, Barcelona, Spain

[6] Department of Chemistry, University College London, London, United Kingdom

*Address correspondence to: Lorena Ruiz-Pérez; lorena.ruiz@ub.edu

## Abstract

Flicker spectroscopy is a widely used approach to characterise the mechanical properties of soft biomolecular assemblies from their thermal shape fluctuations, but its application at the nanoscale has been limited by the spatial resolution of optical microscopy. Here, we couple Liquid-phase Transmission Electron Microscopy (LTEM) with Helfrich fluctuation analysis to extend flicker spectroscopy to individual assemblies in the 10-200 nm range. Access to wavevectors up to about 6 $nm^{-1}$, approximately 200-fold beyond the optical diffraction limit, enables direct extraction of bending rigidity $\kappa$ from short-wavelength shape fluctuations. After benchmarking the method against phosphatidylcholine liposomes ($\kappa \approx 10\ k_BT$), we investigated the mechanical properties of amyloidogenic oligomers (Aβ42, Aβ40, tau) and PEG-PLA polymer micelles. We found that the bending rigidity of Aβ42 oligomers increases with their size, whereas that of polymer micelles is largely size-independent. These results illustrate the potential of LTEM-based flicker spectroscopy to characterise the mechanical properties of individual nanoscale assemblies and their dependence on molecular composition, size and environment.

# Introduction

The mechanical properties of biological nanoassemblies occupy a regime that has long resisted direct experimental interrogation. Soft matter at the nanoscale is governed by a balance between thermal energy $k_BT$ and elastic restoring forces that manifest through continuous, spontaneous shape fluctuations. These fluctuations are not noise; they are the physical signature of a material’s mechanical identity, encoding bending rigidity $\kappa$ and interfacial tension $\sigma$ across a spectrum of spatial modes spanning from the particle radius down to molecular length scales. Reading that spectrum quantitatively is the central challenge of nanoscale soft-matter mechanics, and it is a challenge that existing experimental tools have, until now, met only partially (1, 2).

Bending rigidity and interfacial tension are not peripheral descriptors; they are primary determinants of assembly behaviour. The bending rigidity $\kappa$ governs resistance to curvature deformation and therefore controls membrane shape transformations, vesicle budding, and the formation of higher-order architectures (3, 4). The interfacial tension $\sigma$ sets the energetic cost of creating or enlarging an interface between two phases, driving processes as diverse as membrane fusion, protein adsorption, and the self-assembly of amphiphilic nanostructures (5, 6). Together, these parameters define the mechanical fingerprint of a soft assembly, encoding information about internal molecular packing, hydration state, and intermolecular cohesion that structural imaging alone cannot provide (7, 8). For lipid bilayers, the vast literature on $\kappa$ and $\sigma$ reflects the central role of membrane mechanics in cellular physiology. The corresponding landscape for nanoscale protein aggregates and synthetic polymer nanoparticles, by contrast, remains sparsely mapped.

Two scientific domains make this gap particularly pressing. In neurodegeneration, the early stages of Alzheimer’s and related diseases are dominated by soluble oligomers of intrinsically disordered peptides such as amyloid-β (Aβ42, Aβ40) and tau, whose cytotoxicity is increasingly attributed not to a single molecular structure but to a combination of chemical reactivity and mechanical properties (9, 10). Soft, highly fluctuating oligomers interact with lipid membranes in mechanically distinct ways from rigid aggregates (11, 12); yet no technique has directly measured the bending rigidity of individual oligomers because no method can access both the required spatial resolution and the fluctuation spectrum simultaneously. In nanomedicine, the therapeutic performance of block-copolymer micelles used for drug encapsulation is sensitive to interfacial stiffness and deformability, which regulate cellular uptake, biodistribution, and drug release kinetics (13, 14). Quantitative access to $\kappa$ and $\sigma$ at the single-particle level, across assemblies spanning 10 to 200 nm, is therefore a prerequisite for mechanistic understanding in both domains.

Established techniques probe these parameters at the large length scale. Micropipette aspiration (15) and optical flicker spectroscopy on giant unilamellar vesicles (GUVs) (16) deliver precise $\kappa$ and $\sigma$ values but require micrometer-scale objects. Atomic force microscopy (AFM) can indent sub-micron particles (17, 18), but contact-mode indentation perturbs the thermal fluctuations that encode equilibrium elastic properties, and it yields force-indentation curves rather than thermodynamic constants. The fundamental barrier is the diffraction limit of light:

all optical methods are restricted to wavevectors $q \lesssim \pi/\lambda \approx 3\ \mu m^{-1}$. This is physically consequential, not merely a technical inconvenience. In the Helfrich fluctuation spectrum, the bending-rigidity term $\kappa q^4$ dominates only at large $q$, so experiments confined to the low-$q$ regime must infer $\kappa$ by extrapolation, with uncertainty that diverges as the particle radius shrinks (19, 20). For assemblies with radii below approximately 50 nm, the curvature-dominated fluctuation modes lie entirely outside the optical window, rendering bending rigidity experimentally inaccessible (21).

Liquid-phase Transmission Electron Microscopy (LTEM) provides the resolution required to break through this barrier (22, 23). By imaging specimens encapsulated within a sealed silicon nitride liquid cell, LTEM achieves nanometer spatial resolution and millisecond temporal sampling in native aqueous conditions (24, 25). Under low electron-dose conditions (dose rate $< 10\ e^{-1}/Å^2 \cdot s$), the conformational dynamics of soft biological assemblies are preserved without measurable radiation damage (26, 27), making LTEM image series a genuine record of equilibrium thermal fluctuations rather than beam-induced artefacts. Crucially for mechanics, LTEM extends the accessible wavevector range to $q_{max} \approx 6\ nm^{-1}$, two orders of magnitude beyond the optical diffraction limit and far into the regime where bending rigidity controls the fluctuation spectrum. This wavevector reach enables clean, direct extraction of $\kappa$ from the high-$q$ slope of the mean-squared fluctuation spectrum, without reliance on low-$q$ extrapolation.

Flicker spectroscopy is an established method for determining the bending rigidity and interfacial tension of lipid membranes from their thermal shape fluctuations and has recently been extended to membraneless biomolecular condensates (28). These studies have highlighted the importance of accounting for the imaging geometry when extracting mechanical parameters from fluctuation spectra (29) and of considering the contribution of membrane viscosity to the relaxation of fluctuation modes (30). Although mechanical properties can be determined from thermal fluctuations at nanometre length scales using scattering techniques, the spatial resolution of optical microscopy has limited the application of flicker spectroscopy to individual nanoscale assemblies. Liquid-phase transmission electron microscopy offers a means of overcoming this limitation, as demonstrated by the quantitative characterisation of thermal interfacial fluctuations in nanoparticle supracrystals using capillary wave theory (31). Here, we build on these developments by investigating whether the bending rigidity and interfacial tension of individual nanoscale soft-matter assemblies can be determined from their shape fluctuations imaged by liquid-phase electron microscopy. This approach opens the possibility of characterising the mechanical properties of individual protein oligomers and establishing how these properties depend on molecular composition, assembly size and interactions with other aggregates.

Building on previous applications of capillary wave analysis to liquid-phase electron microscopy (31) and recent developments in flicker spectroscopy of biomolecular condensates (28), we investigate the extension of Helfrich-based flicker spectroscopy to individual nanoscale soft-matter assemblies. We develop a computational framework for contour extraction, Fourier mode decomposition and fluctuation spectrum analysis, taking into account the specific imaging geometry of LTEM (29). Using phosphatidylcholine liposomes as reference systems, we apply this approach to Aβ42, Aβ40 and tau oligomers and PEG-PLA polymer micelles to investigate how their mechanical properties depend on molecular composition, size and environment. In particular, we explore whether interactions with amyloid fibrils influence the mechanical properties of protein oligomers.

# Results

## Imaging of Biomolecular Assemblies

We imaged PC liposomes, Aβ42, Aβ40, tau oligomers, and PEG-PLA micelles in phosphate-buffered saline using a Liquid Transmission Electron Microscope operated under low-electron-dose conditions (dose rate < 10 $e^{-1}/å^2 \cdot s$) to preserve native conformational dynamics. Each sample was enclosed within a liquid cell formed by two thin silicon nitride membranes (~50 nm thick), maintaining a fully hydrated environment throughout imaging. Cumulative electron doses for each recorded video are listed in Table S1. Time-resolved image sequences were processed with a customised computational pipeline built on the SimpliPyTEM framework (32), incorporating contrast enhancement, Gaussian blurring ($\sigma = 1.5$ nm), and frame averaging (0.25 s per frame). From each sequence, the assembly-liquid interface was extracted as a closed contour (shown in green, Fig. 1, Step 2), resampled to uniform arc length (Step 3), and analysed to yield the radial deformation field $u(\theta, t)$ with respect to the time-averaged mean shape (Steps 4-5). Fourier decomposition of this deformation field produces the mode-resolved fluctuation spectrum (Step 6), from which mechanical parameters are extracted by fitting (Step 7). Full details of the contour extraction algorithm, radial fluctuation calculation, and spectral decomposition are provided in Section 1 of the Supplementary Materials (Fig. S1).

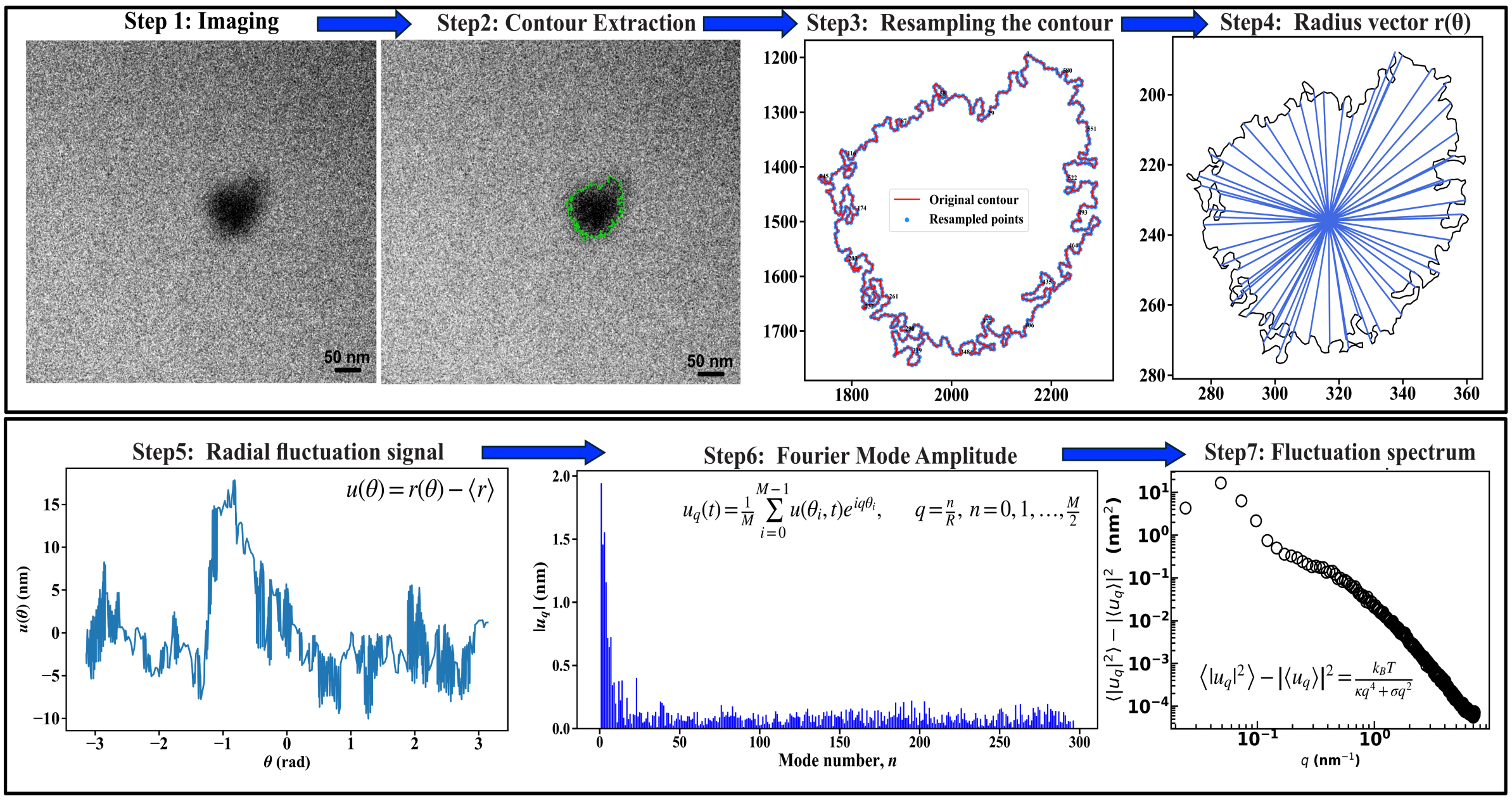

**Fig. 1.** Workflow for LTEM-based flicker spectroscopy. Step 1: representative LTEM micrograph of a hydrated soft assembly in the liquid cell. Step 2: automated contour extraction at the assembly-liquid interface (green overlay). Step 3: resampled closed contour. Steps 4-5: radial deformation field $u(\theta, t)$ computed relative to the time-averaged mean shape. Step 6: Fourier decomposition of radial fluctuations into normal modes. Step 7: time-averaged mean-squared fluctuation spectrum $\langle |u(q)|^2 \rangle$ plotted against wavevector q. Fitting in the low-q (interfacial tension) and high-q (bending rigidity) regimes extracts $\sigma$ and $\kappa$, respectively. Scale bar: 50 nm.

## Validation: Mechanical Properties of PC liposomes

To validate the framework, we first applied it to PC liposomes (~100 nm diameter), a system whose bending rigidity has been characterized extensively across multiple techniques and whose value therefore serves as a stringent benchmark (6, 33). Fig. 2 presents LTEM micrographs of a PC liposome undergoing thermal fluctuations, the extracted and resampled contours, and the resulting fluctuation spectrum. Fitting the corrected spectrum with Eq. 3 recovers a bending rigidity of approximately 10 $k_BT$ consistent with a fluid lipid bilayer (Fig. 2C). Reported bending rigidities for PC-family lipids span a wide range across the literature, from approximately 3 to more than 30 $k_BT$, reflecting genuine lipid-specific differences (PC (Soy) vs. DOPC vs. POPC), technique-dependent systematics (flicker spectroscopy vs. micropipette aspiration vs. AFM vs. X-ray scattering), and variability in experimental conditions (Table 1) (7). Our value of ~10 $k_BT$ lies within the range reported for PC-family lipids by flicker- and fluctuation-based methods (11-16 $k_BT$), the methodological class most directly analogous to LTEM-flicker spectroscopy. The lower value relative to stiffer synthetic lipids such as DOPC and POPC is physically expected: L-α-PC (soy) is a heterogeneous mixture of unsaturated species forming a loosely packed, fluid bilayer that is intrinsically less rigid than pure synthetic PC membranes (34). This agreement validates the LTEM-flicker spectroscopy platform as a reliable tool for extracting bending rigidity of nanoscale soft assemblies in their native hydrated state. The fitted spectral exponents follow the Helfrich prediction, and the recovered $\kappa$ for PC liposomes agrees with literature values to within experimental uncertainty. This confirms that measured fluctuations arise from genuine thermal motion rather than instrument noise or beam-induced artefacts.

As a further validation, the platform was also applied to DOPC liposomes (Figure S4), a well-characterised single-component bilayer system whose bending rigidity has been extensively reported by multiple techniques. Fitting the corrected spectrum with Eq. 3 recovers a bending rigidity of approximately 26.2 $k_BT$, consistent with established flicker-spectroscopy estimates for DOPC (19). The higher value relative to PC (soy) (~10 $k_BT$) is physically expected: DOPC forms a more structurally uniform bilayer than the heterogeneous unsaturated mixture in L-α-PC (soy), and therefore exhibits greater membrane rigidity (34). This further corroborates that LTEM-flicker spectroscopy accurately resolves lipid-specific mechanical differences across PC-family bilayers.

The interfacial tension values extracted from LTEM flicker spectroscopy are systematically higher (Fig. 2D) than those reported for free-standing lipid bilayers in bulk solution by conventional optical flicker spectroscopy. Two intrinsic physical mechanisms account for this elevation. First, the thin-film geometry of the LTEM liquid cell, in which the solvent layer is confined between two rigid silicon nitride windows (~100-200 nm thick), suppresses the long-wavelength hydrodynamic modes that partially screen interfacial free energy in bulk, effectively augmenting the measured $\sigma$ relative to bulk-solution values (35). Second, the small radius of the liposomes and assemblies studied here (R ~ 50 nm) introduces a size-dependent curvature stress: in highly curved assemblies, the outer leaflet is stretched and the inner leaflet compressed relative to the planar reference state, generating an excess elastic surface pressure that contributes to the apparent interfacial tension through the relationship $\sigma \approx \kappa/R^2$ (3, 7). Both contributions are intrinsic to the LTEM measurement geometry and the nanoscale dimensions of the assemblies; together they quantitatively account for the systematically elevated $\sigma$ values observed across all assembly types in this study.

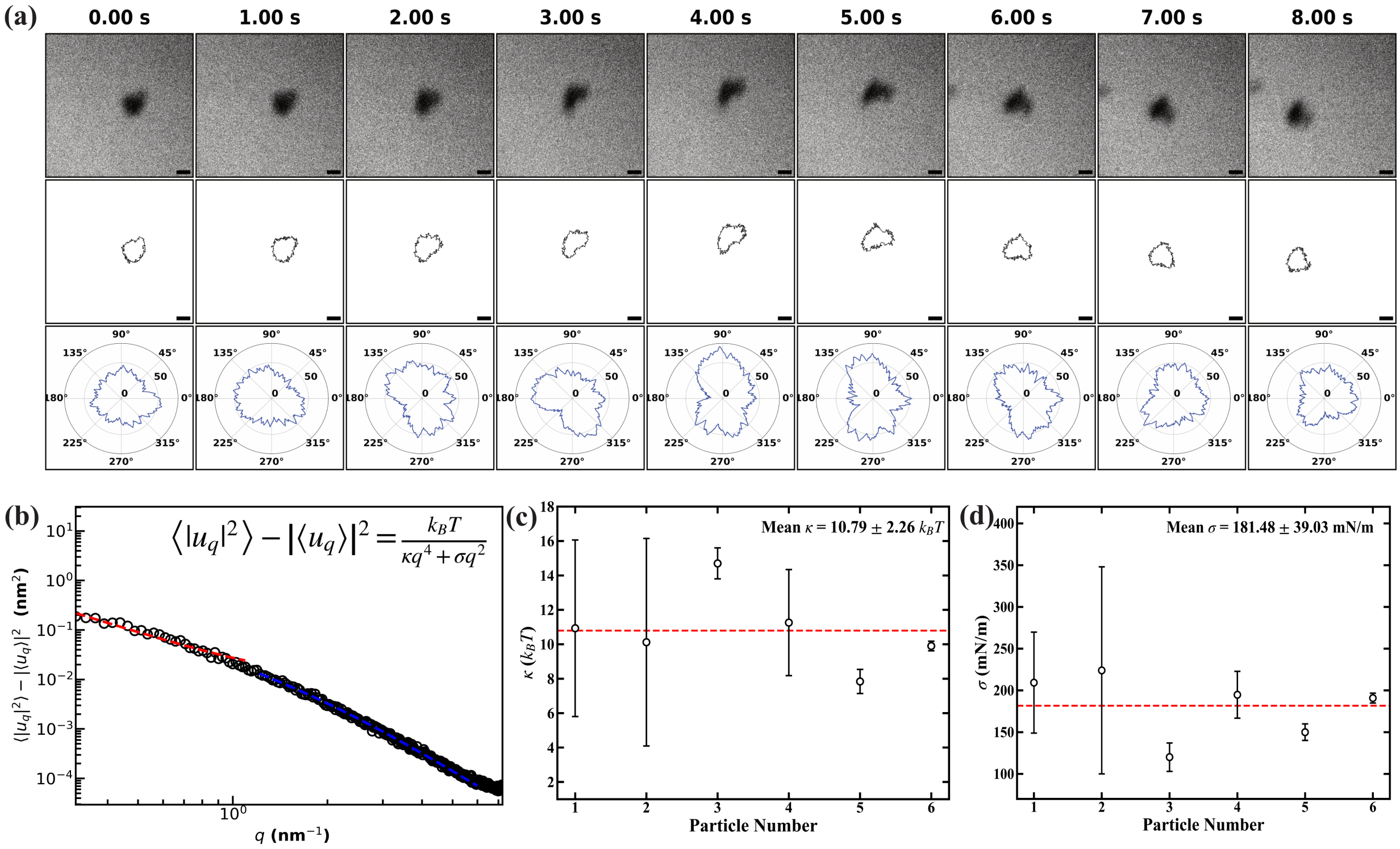

**Fig. 2.** LTEM imaging and mechanical characterization of PC liposomes (~100 nm). (A) Representative time series of LTEM micrographs showing thermal shape fluctuations; lower panel: extracted green contour (left) and polar plot of contour amplitude versus time (right). (B) Mean-squared fluctuation spectrum $\langle |u(q)|^2 \rangle$ versus wavevector q, showing the two-regime behavior characteristic of Helfrich theory. (C) Bending rigidity $\kappa$ and (D) interfacial tension $\sigma$ extracted by fitting the high-q and low-q regimes, respectively. Error bars denote standard deviation over multiple frames. Scale bar: 50 nm.

| System | E (MPa) | $\kappa$ ($k_BT$) | Method | Reference |
| --- | --- | --- | --- | --- |
| EggPC liposomes | 1.97 | 3.4 | AFM, spherical tip | (36) |
| PC liposomes | 19.68 | ~34 | AFM, pyramidal tip | (36) |
| DOPC | 13 | ~22.5 | AFM | (37) |
| EggPC | - | 11-16 | Flicker spectroscopy | (38) |
| DPPC | - | ~10 | CG-MD simulation | (39) |
| DOPC | - | ~20-21 | X-ray / micropipette aspiration | (34) |
| DOPC | - | 15-30 | Flicker spectroscopy (range) | (19) |
| POPC | - | ~21-30 | MD simulations | (40) |
| h-Soy PC | - | 8.4 | NSE spectroscopy | (41) |
| PC (this work) | - | ~10 | LTEM-flicker spectroscopy | Present work |

**Table 1.** Literature values of bending rigidity for PC-family lipid bilayers, measured by different techniques. The LTEM-flicker spectroscopy value recovered in this work (~10 kBT, bottom row) is consistent with flicker- and fluctuation-based estimates for PC-family lipids. E denotes the elastic modulus of lipid measured using different techniques in the literature.

## Mechanical Properties of Amyloidogenic Oligomers

Fig. 3A shows an oligomeric Aβ42 assembly imaged by LTEM, with its liquid interface extracted in Fig. 3B. Fitting the fluctuation spectrum (Fig. 3C) yields both bending rigidity and interfacial tension, while the inset records the temporal evolution of fluctuation amplitude across video frames, confirming sustained thermal activity throughout the acquisition. The recovered bending rigidity falls below 10 $k_BT$, indicating that Aβ42 oligomers are substantially more compliant than the PC liposome benchmark, consistent with their lack of a rigid hydrophobic bilayer and the prevalence of disordered, dynamic conformations in early aggregates (9, 42).

The measured interfacial tension of Aβ42 oligomers exceeds values typical of lipid bilayers in the larger size regime (> ~50 nm), while smaller oligomers fall below the water-air interface reference value (~72 mN m−1), indicating a size-dependent progression in surface organization. Several physical mechanisms contribute. Partially exposed hydrophobic residues at the oligomer-liquid interface, specifically the central hydrophobic cluster (residues 17-21) and the C-terminal hydrophobic segment, generate a large free-energy penalty for water contact analogous to the classical hydrophobic effect (43, 44). The thin-film geometry of the LTEM liquid cell, with a typical solvent thickness of 100-200 nm between silicon nitride windows, imposes geometric confinement on the solvent, which can augment the effective interfacial free energy relative to bulk-phase measurements (35). Furthermore, partially ordered peptide chains at the oligomer surface contribute an entropic surface tension from chain stiffness and restricted conformational freedom that adds to the purely enthalpic hydrophobic contribution (45). The high interfacial tension coexists with low bending rigidity, a mechanically distinctive combination: the oligomer interface is energetically costly to create yet accommodates large shape fluctuations. This profile is compatible with the transient and promiscuous character of early Aβ42 oligomers, which fluctuate rapidly in shape while maintaining the interfacial free-energy penalty that thermodynamically incentivizes further aggregation (9, 46).

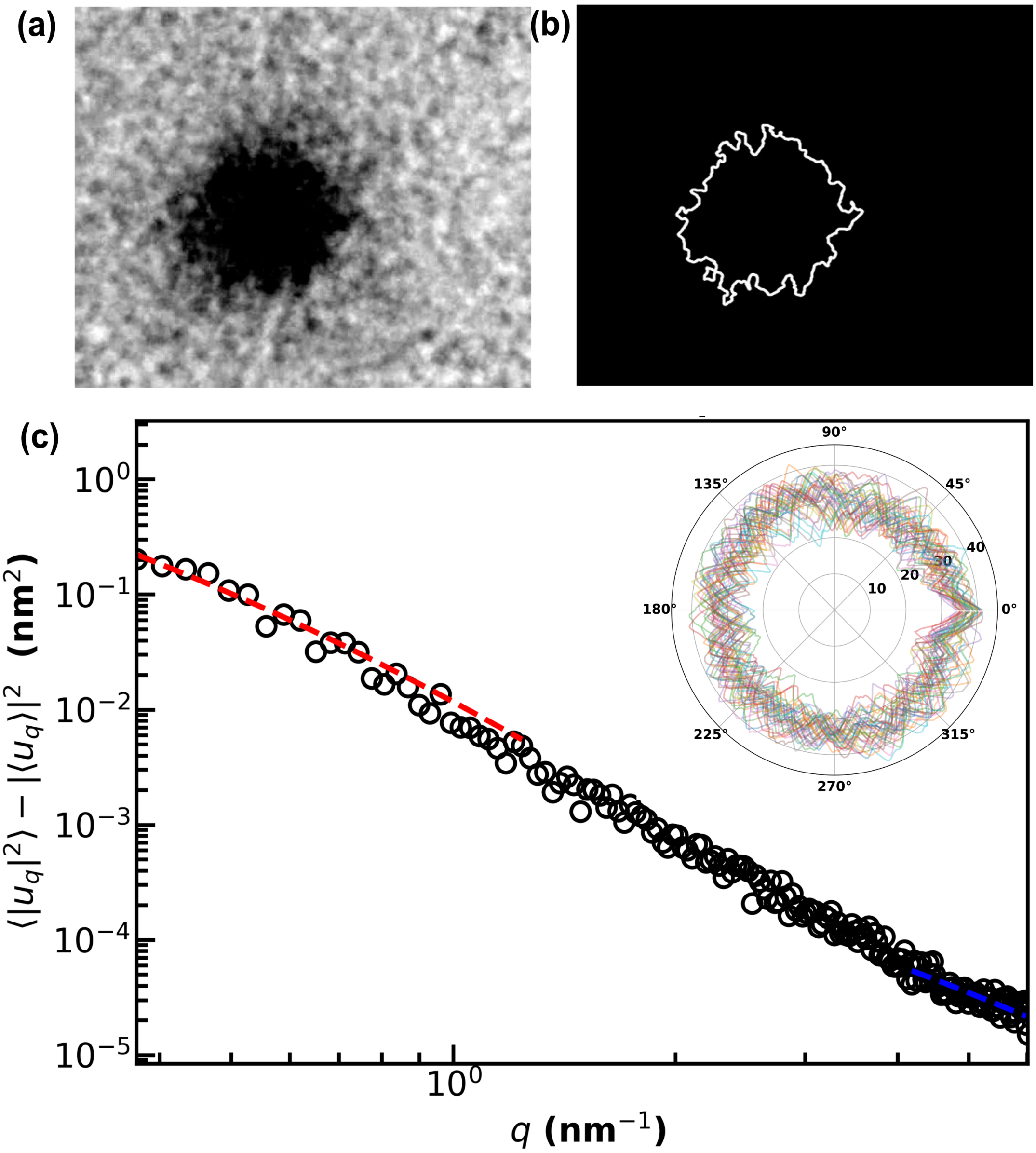

**Fig. 3.** LTEM imaging and fluctuation analysis of Aβ42 oligomers. (A) Representative LTEM micrograph of a hydrated Aβ42 oligomeric assembly in PBS. (B) Extracted oligomer-liquid interface (green contour). (C) Mean-squared fluctuation spectrum $\langle|u(q)|^2\rangle$ versus wavevector q; fitted in the low-q regime for $\sigma$ and high-q regime for $\kappa$. Inset: temporal evolution of contour fluctuation amplitude across video frames. Scale bar: 50 nm.

A distinctive capability of the LTEM platform is the ability to observe the same class of assemblies in different microenvironmental contexts and to quantify how mechanical properties change with environment. Fig. 4 compares Aβ42 oligomers in solution (Fig. 4A) with oligomers associated with an amyloid fibril surface within the same liquid cell (Fig. 4B); fibril-associated oligomers are defined operationally as those whose segmented contour makes direct contact with, or lies within one particle diameter of, the segmented fibril edge as determined from the LTEM micrographs. Both bending rigidity and interfacial tension increase substantially for fibril-associated oligomers (Fig. 4C), a trend that persists across oligomers of different sizes (Figs. 4D–4E).

This mechanical stiffening is compatible with a scenario in which oligomers that encounter amyloid fibril surfaces undergo a change in their mechanical state prior to any structural conversion. Within the theoretical framework of secondary nucleation (47, 48), the increased bending rigidity of fibril-associated oligomers would indicate suppression of transverse conformational fluctuations, signalling a transition from an entropy-dominated flexible object in solution to a mechanically more constrained state, which could lower the elastic penalty for adopting ordered conformations and thereby decrease the free-energy barrier for further assembly at the fibril surface. Concurrently, elevated interfacial tension in fibril-associated oligomers provides a thermodynamic incentive to minimise the exposed oligomer–liquid interface through favourable fibril contact, which would reduce the interfacial contribution to any downstream nucleation barrier. These two effects, mechanical pre-organisation and interfacial free-energy reduction, are compatible with cooperative facilitation of secondary relative to primary nucleation. We stress, however, that the present measurements report mechanical state rather than conformational order or nucleation rate; the mechanistic interpretation is a hypothesis compatible with the data but would require quantitative kinetic measurements, such as those in refs (47, 48), to test directly.

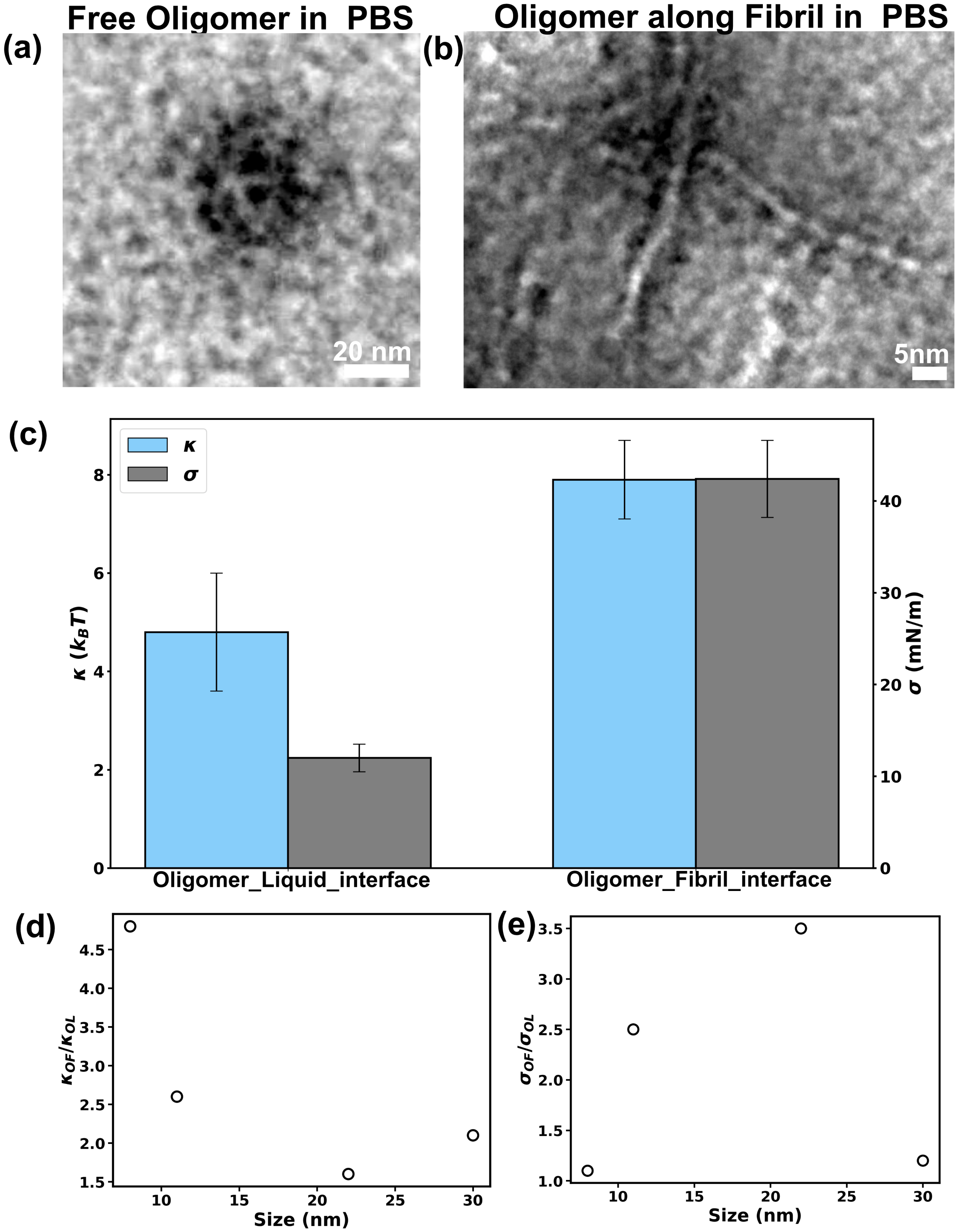

**Fig. 4.** Fibril-induced mechanical stiffening of Aβ42 oligomers. LTEM micrographs of oligomers (A) freely dispersed in solution and (B) associated with an amyloid fibril surface. (C) Comparison of $\kappa$ and $\sigma$ for 22-nm-diameter oligomers at the liquid interface (OL) versus the fibril-liquid interface (OF). (D,E) Size-dependent relative bending rigidity ($\kappa_{OF}/\kappa_{OL}$) and relative interfacial tension ($\sigma_{OF}/\sigma_{OL}$), demonstrating that fibril-induced stiffening is independent of oligomer size. Scale bars: 50 nm.

## Size-Dependent Mechanical Scaling

Figs. 5 and 6 show the size-dependent variation of $\kappa$ and $\sigma$ for Aβ42 (Figs. 5a, 6a), tau (Figs. 5b, 6b), Aβ40 (Figs. 5c, 6c), and PEG-PLA micelles (Figs. 5d, 6d) across particle diameters from approximately 10 to 90 nm. For Aβ42 oligomers, bending rigidity follows a power-law scaling $\kappa \propto d^b$ with exponent $b \approx 0.77$ (Fig. S2). The sublinear growth indicates that while larger oligomers are stiffer, rigidity accumulates more slowly than size, implying a loosely packed interior where additional material contributes less efficiently to curvature resistance. This behavior is inconsistent with uniform densification of a homogeneous elastic core and instead points to a heterogeneous internal architecture, consistent with the structurally disordered nature of early-stage aggregates (49).

Interfacial tension scales substantially more steeply, as $\sigma \propto d^b$ with $b \approx 3.4$, indicating that interfacial energetics evolve far more rapidly with size than bending compliance. This decoupling is mechanically significant: in large oligomers, interfacial energy dominates the mechanical response, suppressing long-wavelength fluctuations and conferring structural stability on mature aggregates that exceeds what bending rigidity alone would predict. The steep scaling further implies progressive structural reorganisation at the oligomer surface as aggregates grow, potentially involving increased molecular ordering, greater hydrophobic burial efficiency, or changes in surface-exposed secondary structure content. For Aβ40 and tau, the number of particles measured at each size is insufficient for reliable power-law fitting; the available data for these species are directionally consistent with size-dependent stiffening in $\kappa$, but the present dataset cannot establish a shared mechanistic origin across all three peptides. Whether the strong size scaling documented here for Aβ42 reflects a general feature of amyloidogenic protein aggregation or a sequence-specific property of this peptide remains an open question that a larger comparative dataset across peptide sequences could address.

PEG-PLA micelles exhibit mechanically distinct behaviour: bending rigidity is approximately constant at $\kappa = 11.4 \pm 4.8\ k_BT$ across the measured size range, while interfacial tension scales with a comparably steep power-law exponent, $b \approx 2.5$ vs 3.4 for Aβ42. The size-invariant rigidity is physically consistent with a structurally uniform corona in which local mechanical properties are set by molecular composition (chain chemistry, grafting density, and inter-chain cohesion) rather than by overall particle dimensions (50). The comparably steep $\sigma$ scaling between micelles and protein oligomers, despite fundamentally different $\kappa$ behaviour, suggests that the geometric increase in surface area with size imposes a universal interfacial free-energy cost governed primarily by surface-area growth, with molecular composition and interfacial chemistry modulating the absolute magnitude but not the fundamental scaling behaviour.

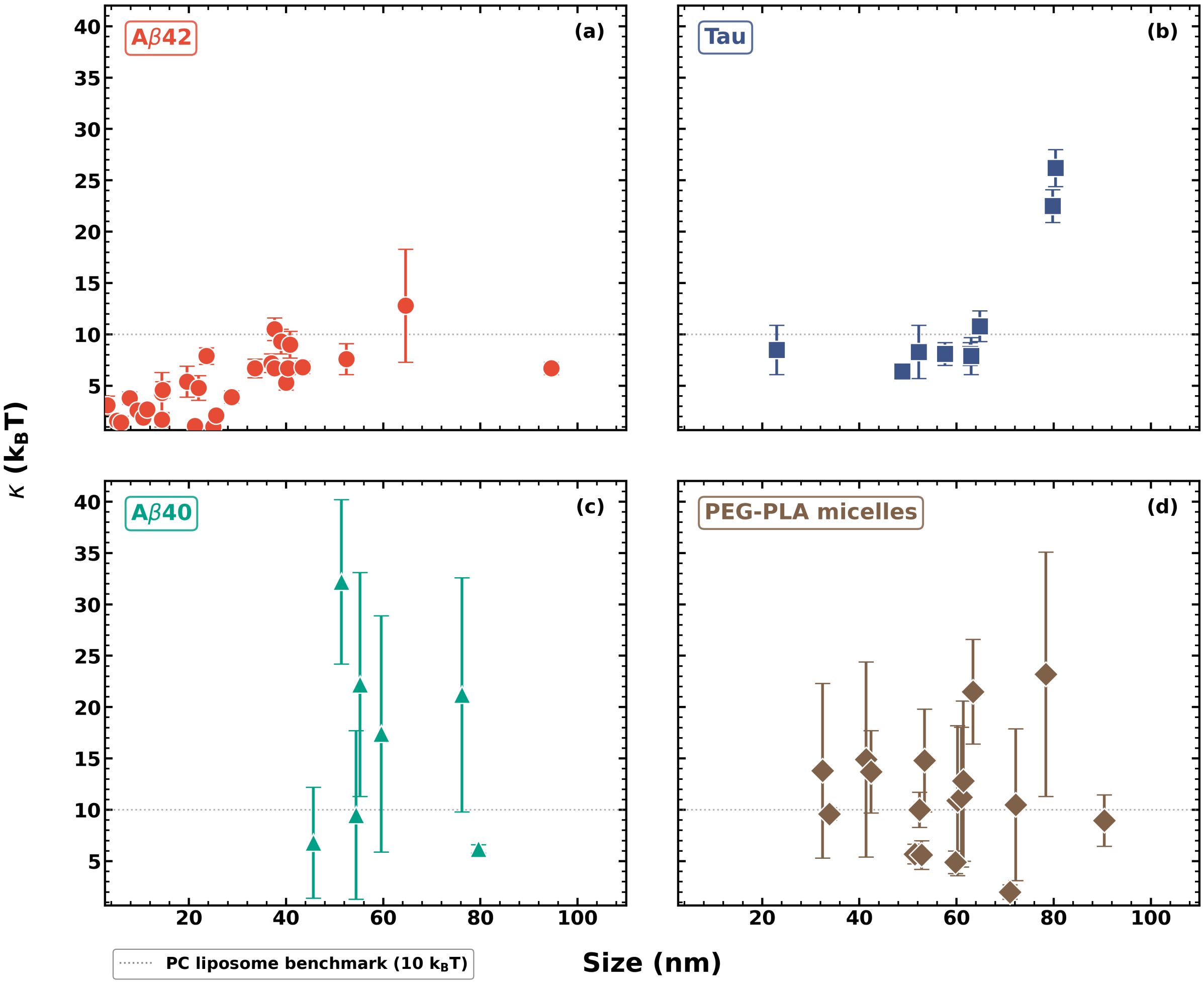

**Fig. 5.** Size-dependent mechanical scaling of soft biopolymer assemblies. Bending rigidity $\kappa$ as a function of particle diameter d for (a) Aβ42 oligomers, (b) tau oligomers, (c) Aβ40 oligomers, and (d) PEG-PLA micelles. For Aβ42, $\kappa$ follows a power-law with exponent b ≈ 0.77 (sublinear). Micelle $\kappa$ is size-independent (mean 11.4 ± 4.8 kBT). All fittings are shown in Figure S2. Error bars represent standard error from individual fluctuation spectrum fits.

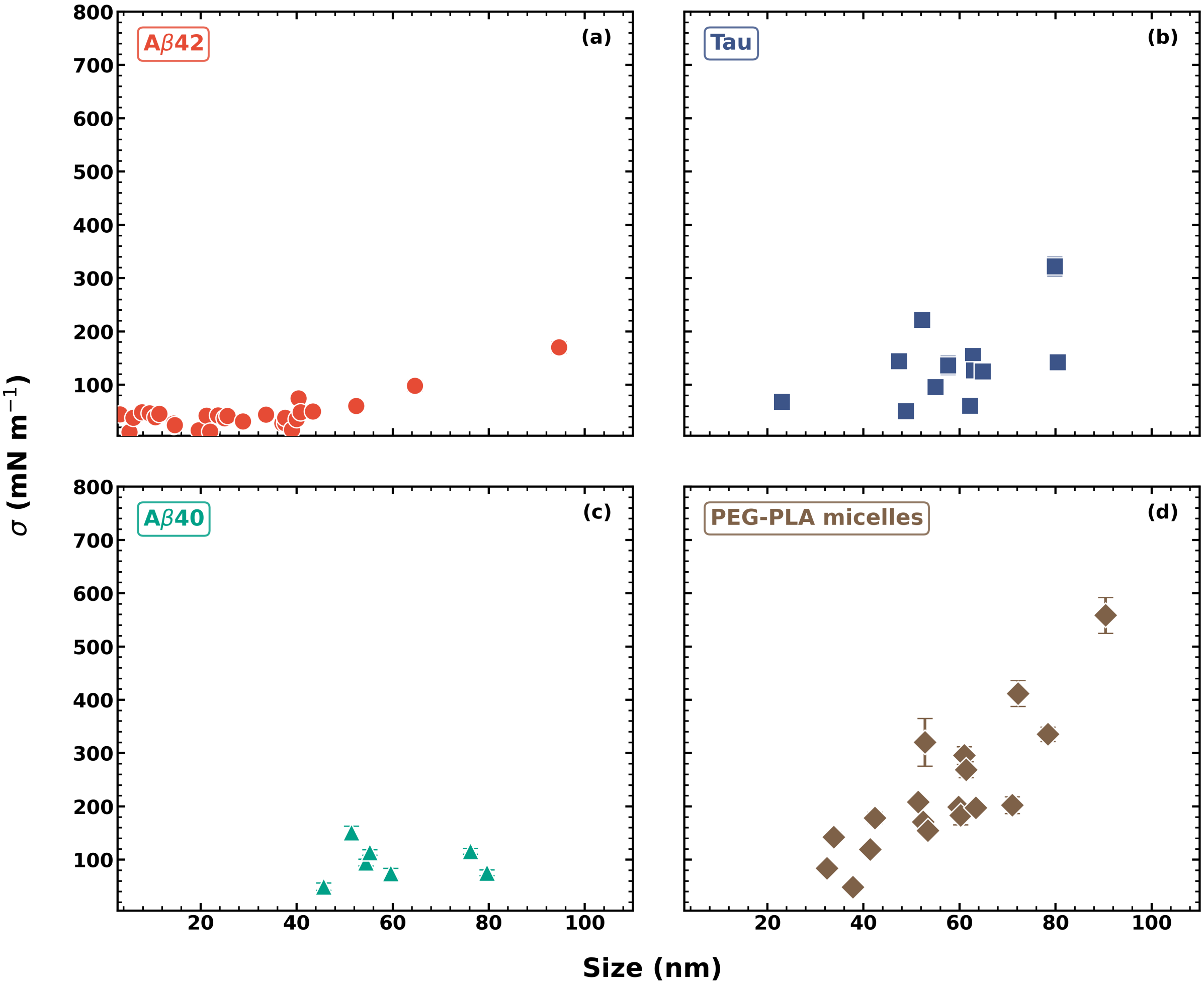

**Fig. 6.** Size-dependent mechanical scaling of soft biopolymer assemblies. Interfacial tension $\sigma$ as a function of particle diameter d for (a) Aβ42 oligomers, (b) tau oligomers, (c) Aβ40 oligomers, and (d) PEG-PLA micelles. For Aβ42, $\sigma$ follows a power-law with exponent b ≈ 3.4 (superlinear). Micelle $\sigma$ scales with an exponent b ≈ 2.5. All fittings are shown in Figure S3. Error bars represent standard error from individual fluctuation spectrum fits.

## Comparative Mechanical Landscape

Fig. 7 presents bending rigidity and interfacial tension for all four assembly types (Aβ42, Aβ40, tau, and micelle) at fixed structural diameters of approximately 52 nm and 100 nm PC Liposomes, enabling a direct cross-system mechanical comparison free from size-scaling effects. All oligomers and micelles exhibit bending rigidity below 10 kBT, suggesting that significant mechanical compliance may be a broadly shared characteristic of nanoscale soft assemblies at this size scale, spanning both protein-based and synthetic systems, though the generality of this observation across the full diversity of biological matter remains to be systematically established. The distinction between protein oligomers and polymer micelles is nonetheless striking in a different dimension: at equivalent size (~52 nm), PEG-PLA micelles exhibit the lowest bending rigidity of all assemblies examined ($\kappa \approx 5.8$ kBT), reflecting the high conformational flexibility of the extended PEG corona. Despite this mechanical compliance, PEG-PLA micelles display by far the highest interfacial tension ($\sigma \approx 320$ mN m$^{-1}$; Fig. 7b), compatible with the dense hydrophobic PLA core presenting a sharp, energetically costly interface to the aqueous phase. The decoupling of low $\kappa$ and high $\sigma$ in polymer micelles contrasts with the protein oligomers, where both parameters increase together with size.

Among the protein species, Aβ40 and Aβ42 display interfacial tensions of the same order of magnitude at 52 nm ($\sigma \approx 97$ and 60 mN $m^{-1}$, respectively), though Aβ40 is approximately 60% higher, a difference that likely reflects the greater tendency of Aβ40 to form internally ordered assemblies at equivalent structural diameter, compatible with its lower aggregation rate but higher propensity for extended fibril formation (50). The conserved central hydrophobic core shared by both peptides plausibly sets the order-of-magnitude scale of the interfacial free energy in this size regime, with differences in C-terminal sequence modulating the magnitude. Tau oligomers display the highest interfacial tension among the protein species examined, pointing to stronger intermolecular cohesion or a more molecularly ordered interfacial arrangement; the extended, multiply phosphorylatable repeat domain of tau and its propensity to form parallel in-register intermolecular contacts (51) may generate a more compact surface that is energetically more costly to expose to solvent. These differences in interfacial tension carry direct functional consequences: higher $\sigma$ provides a stronger thermodynamic driving force for surface-minimising assembly, compatible with the distinct aggregation kinetics and fibril morphologies of tau relative to Aβ (52).

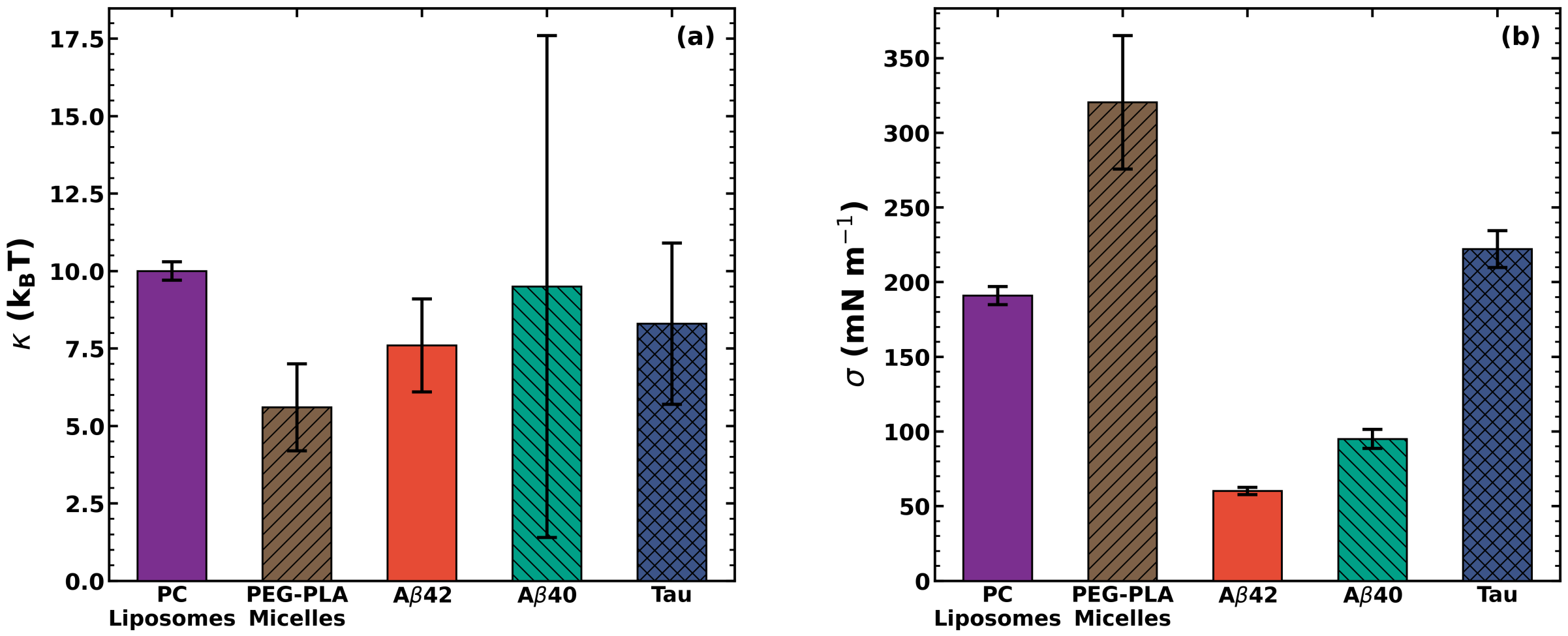

**Fig. 7.** Comparative mechanical landscape of soft biopolymer assemblies at a fixed structural diameter of ~52 nm and 100 nm for PC liposomes. (a) Bending rigidity $\kappa$. (b) Interfacial tension $\sigma$. All oligomers and micelles exhibit $\kappa < 10$ $k_B$T, confirming nanoscale mechanical softness across system types. Aβ40 displays approximately 60% higher interfacial tension than Aβ42 at equivalent diameter ($\sigma \approx 97$ and 60 mN $m^{-1}$, respectively), while tau shows the highest $\sigma$ among the protein species. PEG-PLA micelles show the lowest $\kappa$ but the highest $\sigma$ at equivalent size, illustrating that bending compliance and interfacial rigidity can be mechanically decoupled in synthetic polymer assemblies. Error bars represent standard error from multi-particle averaging.

## Discussion

This work introduces a new experimental paradigm for soft-matter mechanics: fluctuation-based characterisation of individual nanoscale assemblies in their native hydrated environment, resolved at the spatial scales at which bending rigidity and interfacial tension actually manifest. By reformulating the classical Helfrich flicker spectroscopy framework for electron-microscopy image series and deploying it on a Liquid Transmission Electron Microscope, we cross a resolution threshold that has constrained fluctuation-based mechanics to the micrometer scale for more than four decades. The critical enabler is wavevector reach; access to the high-q regime of the thermal undulation spectrum, where bending rigidity dominates and from which $\kappa$ can be extracted directly rather than inferred by extrapolation, makes it possible to characterise assemblies as small as 10 nm with the same quantitative rigour previously reserved for giant vesicles and erythrocyte membranes.

What this platform reveals, beyond validation, is that nanoscale soft matter possesses a mechanical landscape far richer than its structural diversity alone would suggest. The separation between bending compliance and interfacial energetics in protein oligomers, the mechanical stiffening that fibril surfaces imprint on nearby oligomers, and the size invariance of polymer micelle rigidity all represent physical behaviours that structural imaging cannot predict and that bulk rheology cannot resolve. These observations provide mechanical parameters that can inform models of protein aggregation, secondary nucleation, and nanoparticle-membrane interactions, and they quantify physical properties that were previously inaccessible at this scale. The ability to track mechanical changes in a single assembly class across environments, comparing oligomers in solution with oligomers at a fibril surface, suggests a route to mechanically informed kinetic models of aggregation; whether such models succeed in connecting mechanical state to nucleation rate is a question the platform now makes tractable.

Several frontiers open directly from this foundation. Systematic variation of liquid-layer thickness using chips with different spacer heights, complemented by solution-phase measurements such as dynamic light scattering or small-angle X-ray scattering, will enable systematic separation of intrinsic interfacial tension from any confinement contribution attributable to the measurement geometry. The temporal autocorrelation of fluctuation modes, accessible in the same LTEM time series, will deliver the effective shear viscosity of the surrounding medium as a third mechanical parameter, completing a multiparameter mechanical fingerprint from a single experiment. Correlative workflows that combine LTEM-flicker spectroscopy with cryo-EM structure determination at atomic resolution will ultimately link structural heterogeneity to mechanical variability at the individual-particle level. The platform is inherently general: any assembly that presents a liquid interface and fluctuates on the timescale of the LTEM frame rate is a candidate for analysis, from lipid-protein condensates and liquid-liquid phase-separated droplets (53) to therapeutic exosomes and nucleic acid nanostructures. LTEM-flicker spectroscopy therefore positions electron microscopy not merely as a structural tool but as a quantitative mechanical instrument for the full landscape of hydrated nanoscale matter (54).

## Materials and Methods

L-$\alpha$-PC (95%) (Soy) was purchased from Avanti Polar Lipids Inc. Lipid liposomes were prepared by film hydration method as reported in (55). L-$\alpha$-PC from Soy was dissolved in a 2:1 v/v chloroform: methanol solution to a concentration of 5 mg/ml. Lipid films were obtained by evaporating the solvent in a rotary evaporator. The hydration solution (PBS) was added to the lipid film, and the mixture was stirred for 1 hour at 4 °C. The resulting solution was then extruded 31 times through a 100nm polycarbonate membrane using the Avanti Mini Extruder. DOPC liposomes (2.5 mg/ml) were prepared by an identical film hydration and extrusion procedure using DOPC lipids (Avanti Polar Lipids).

Aβ42 (GenicBio) and Aβ40 proteins (Bachem 4014442.1) were both assembled into oligomer and fibril morphologies following previously described methods (56). A stock protein solution was prepared by dissolving 0.1mg of Aβ in 10 μL of DMSO, followed by 5 minutes of vortexing and 10 minutes of sonication. Monomer species were prepared by diluting the Aβ solution in PBS at a concentration of 50 μM. Oligomer species were formed by incubating the monomer solution at 4 °C for 24 hours. To form Aβ fibres, 10 mM HCl was added to the monomer solution in PBS to a final concentration of 50 μM, followed by incubation at 37 °C for 24 hours. Initial sample concentrations were measured using UV-Vis spectroscopy (Nanodrop 8000).

Tau oligomers were prepared following the method of Santambrogio et al. (57). Monomeric K12 (a truncated four-repeat tau domain fragment; 4 µM) was incubated at 37 °C in 250 mM trisodium citrate, 10 mM HEPES (pH 7.4) for 30 minutes.

PEG-PLA micelles were prepared as described in our previous work (58).

## Liquid Transmission electron microscopy (LTEM)

For LTEM imaging, we used liquid-phase holders from DENSsolutions. All data for PC and DOPC liposomes, PEG-PLA micelles, Aβ42, Aβ40, and tau were acquired using the STREAM holder under static conditions. We used a drop-casting method, where 1–1.5 µl of protein solution was drop-cast directly onto the bottom chip. The chips had 0 nm spacers and were plasma-treated before use to render the surface hydrophilic and ensure sample wettability. The liquid layer thickness in each experiment was assessed by STEM-EELS thickness mapping ($t/\lambda$, the inelastic mean free path ratio) acquired at the end of each session (Fig. S5); imaging for fluctuation analysis was restricted to regions where $t/\lambda$ was in the range 0.9–1.1, corresponding to an estimated aqueous-layer thickness of approximately 100–200 nm in PBS at 200 keV, consistent with a thin, uniform bulk-like layer as required by the Helfrich analysis. Regions of substantial membrane bulging or thick liquid accumulation ($t/\lambda > 1.3$) were identified by the thickness map and excluded from quantitative analysis.

Aβ40 was imaged with a JEOL JEM2200 FS microscope equipped with a field emission gun and a low-dose Gatan K2-IS camera in TEM mode. Electrons were accelerated to 200 keV. All images and videos were collected in counted mode using Digital Micrograph v.3.4, and the videos were recorded in dose-fractionation mode. Images were obtained at a rate of 10 frames per second. The images were also automatically corrected for motion, resulting in a final image with reduced motion blur. The images were saved as 32-bit images in Gatan dm3 or dm4 format. For Aβ42, tau, PEG-PLA micelles, and PC and DOPC liposomes, imaging was performed using a JEOL JEM-ARM200F 'NEOARM' transmission electron microscope operated at 200 kV. Compared to the JEOL JEM2200 FS system, this instrument offers major advancements, including a cold field emission gun (cold FEG) and an aberration-corrected condenser lens system. To enable precise electron dose control for beam-sensitive samples, the microscope is equipped with an Electrostatic Dose Modulator (EDM, IDES Inc.), which allows rapid beam blanking (<50 ns) and fine modulation of beam intensity via pulse-width modulation (PWM). High-frame-rate imaging with reduced motion blur is achieved using the IDES Relativity subframing system in combination with a Gatan RIO16 CMOS camera. This configuration enables subframe rates up to 100 kHz, significantly enhancing temporal resolution. To improve detection sensitivity and spatial resolution, imaging at 200 kV also used a Gatan GIF Continuum IS coupled with a K3 direct detection camera.

## Theoretical Framework

Shape fluctuations of a soft interface arise from the competition between thermal energy $k_B T$ and elastic restoring forces. The Helfrich elastic free energy captures this competition through two mechanical parameters, bending rigidity and interfacial tension:

$$F = \kappa/2 \oint C^2 \, dA + \sigma \oint dA \quad (1)$$

where $C$ is the total curvature and the integrals run over the assembly surface. This expression treats the interface as a two-dimensional elastic sheet, assumes deformations small relative to the assembly radius, and neglects spontaneous curvature. Each Fourier mode at wavevector $q$ fluctuates independently, with a time-averaged amplitude set by thermal equipartition. In Fourier space, the mean-squared fluctuation spectrum takes the form:

$$\langle |u(q)|^2 \rangle = k_B T / (\sigma q^2 + \kappa q^4) \quad (2)$$

The denominator reveals the distinct mechanical roles of the two parameters: interfacial tension $\sigma$ suppresses long-wavelength (low-$q$) fluctuations, while bending rigidity $\kappa$ controls the high-$q$ decay. Experimentally, static shape distortions contribute a non-thermal baseline to the raw spectrum. Subtracting this static contribution yields the corrected spectrum:

$$\langle |u(q)|^2 \rangle_{corr} = \langle |u(q)|^2 \rangle_{exp} - \langle |u(q)|^2 \rangle_{static} = k_B T / (\sigma q^2 + \kappa q^4) \quad (3)$$

Fitting Eq. 3 in the low-$q$ regime extracts $\sigma$ and fitting the high-$q$ regime extracts $\kappa$. The LTEM-accessible wavevector window, from $q_{min} = 2/R$ to $q_{max} \approx 6$ $nm^{-1}$ (assuming ~1 nm resolution), spans both regimes within a single experiment. This dual-regime access is the defining quantitative advantage of the LTEM approach: optical flicker spectroscopy, restricted to $q \lesssim 3$ $\mu m^{-1}$, operates almost entirely within the interfacial-tension-dominated low-$q$ regime and cannot directly resolve bending rigidity for assemblies smaller than a few micrometres (19, 21). The temporal decay of each fluctuation mode additionally encodes the shear viscosity of the surrounding medium. For mode $q$, the characteristic relaxation time scales as $\tau_q \propto \eta/(\sigma q + \kappa q^3)$, where $\eta$ is the effective viscosity (59, 60). Analysis of the temporal mode autocorrelation functions thus provides shear viscosity as a third mechanical observable from the same LTEM time-lapse series, a capability that will be explored in future work.

The planar Fourier decomposition underlying Eq. 2 is quantitatively appropriate for the wavevector regime accessed by LTEM, and no spherical-harmonic formulation is required. In optical flicker spectroscopy of giant unilamellar vesicles, only the low spherical-harmonic mode numbers ($l \approx 2$-$20$) are experimentally accessible because the fluctuation wavelengths are comparable to the vesicle radius, making the full spherical-function decomposition necessary. In LTEM, by contrast, the accessible wavevectors satisfy $qR \gg 1$ for typical particle radii $R \sim 5–100$ nm and $q \gtrsim 0.1$ $nm^{-1}$: at these scales each patch of interface responds as a locally flat sheet, and the spherical-harmonic and planar Fourier descriptions converge exactly. Equation 2 therefore constitutes a fully valid and efficient representation of the fluctuation spectrum across the entire accessible LTEM wavevector window. Regarding viscous dissipation: at the high wavevectors accessed by LTEM, bulk hydrodynamic dissipation in the surrounding medium dominates the relaxation dynamics. Surface-viscosity contributions, which enter at order $\eta_s \cdot q$ relative to the bulk contribution $\sim\eta$, are negligible at large $q$ and may be omitted without introducing measurable error in the extracted $\kappa$ and $\sigma$ values (19, 60).

## Acknowledgments

All authors thank the Scientific and Technological Centres CCiTUB at the University of Barcelona, and in particular Lluís López Conesa and Josep Rebled, for their assistance with liquid TEM imaging.

**Funding:** This study was supported by the Spanish National Research Agency (AEI) Proyectos de Generación de Conocimiento [PID2022-138109OB-I00], the Alzheimer’s Association New to the Field award, ERC Consolidator [grant H2020-ERC-2018-CoG 769798 CheSSTag], the Plan de Recuperación Nacional Biotech for Health Project (ADNano), Activitat Científica dels grups de Recerca de Catalunya [SGR-Cat 2021], the Spanish National Research Agency Proyectos I + D + I [PID2020-119914RB-I00] and the FI–Joan Oró predoctoral fellowship from the Agència de Gestió d’Ajuts Universitaris i de Recerca (AGAUR), Generalitat de Catalunya [grant 2025 FI-1 01133]. Lorena Ruiz-Pérez is a Serra Húnter lecturer.

**Competing interests:** The authors declare that there is no conflict of interest regarding the publication of this article.

**Data and materials availability:** All data needed to evaluate the conclusions in this paper are present in the paper and the Supplementary Materials. In addition, the data herein used have been deposited on Zenodo and will be released upon publication.

# Flicker Spectroscopy of Soft Biopolymer Assemblies by Liquid Transmission Electron Microscopy

*Nisha Pawar[1], Zahra Saeidikia[1,2,3], Juan Escudero González[1,3], Peifeng Xu[4], Michele Vendruscolo[4], Giuseppe Battaglia[1,5], and Lorena Ruiz-Pérez[1,3,6*]*

[1] Institute for Bioengineering of Catalunya, IBEC, Barcelona, Spain

[2] Department of Biomedical Sciences, Faculty of Medicine and Health Sciences, University of Barcelona, Barcelona, Spain

[3] Department of Applied Physics, Faculty of Physics, University of Barcelona, Barcelona, Spain

[4] Centre for Misfolding Diseases, Yusuf Hamied Department of Chemistry, University of Cambridge, Cambridge, United Kingdom

[5] Catalan Institution of Research and Advanced Studies, Barcelona, Spain

[6] Department of Chemistry, University College London, London, United Kingdom

*Address correspondence to: Lorena Ruiz-Pérez; lorena.ruiz@ub.edu

**Supplementary**

## Section 1: Details of pipelines for Data Analysis

### 1.1 Contour Extraction and Image Preprocessing:

Video frames were analyzed using custom scripts written in Python (OpenCV library) to extract the membrane contour of each oligomer. Each frame was first converted to grayscale to remove colour information and then smoothed with a Gaussian blur filter ($\sigma = 1.5$ nm, kernel size = $5 \times 5$) to reduce high-frequency noise and enhance edge continuity. The denoised image was then binarized using a fixed global threshold (intensity value = 40), producing a binary mask in which the oligomer appeared as a bright region against a dark background. Contours were extracted from this binary image using the Suzuki-Abe border-following algorithm (Suzuki and Abe, Computer Vision, Graphics, and Image Processing, 1985), as implemented in OpenCV’s findContours function. This algorithm identifies continuous object boundaries by tracing connected edge pixels and reconstructing closed perimeters with high spatial fidelity. We retained only the largest detected contour, corresponding to the main oligomer boundary, for further analysis. The extracted contour coordinates were subsequently resampled at equal arc-length intervals to obtain a uniformly spaced, parameterised representation suitable for Fourier-based analysis of membrane shape fluctuations.

## 1.2 Radial Fluctuation and Fourier Mode Analysis:

The extracted contours were resampled into M equally spaced points along the arc length to ensure uniform spatial resolution. Each contour was converted from pixels to nanometers. We computed the centroid of each contour and obtained the instantaneous radial displacement $r(\theta_i, t)$ as the distance of each contour point from the centroid. The mean radius for each frame, $R(t)$ was subtracted to obtain the fluctuation field. The interfacial fluctuations are given by:

$$u(\theta_i,t) = r(\theta_i,t) - R(t) \tag{S1}$$

where t denotes the frame number in the video, and $\theta_i$ denotes the angular position of the contour sampling points.

The contour fluctuations for each frame were decomposed into discrete Fourier modes using a one-dimensional Fast Fourier Transform (FFT). The amplitude of each mode was calculated according to the following expression:,

$$u_q(t) = \frac{1}{M}\sum_{i=0}^{M-1} u(\theta_i, t)e^{iq\theta_i}\text{ , } q=n/R,\ n=2,3.....M/2 \tag{S2}$$

where n denotes the mode number ($n \geq 2$; modes $n = 0$ and $n = 1$, corresponding to uniform breathing and rigid-body translation respectively, carry no elastic energy and are excluded) and q is the corresponding wave vector, with R representing the mean radius of the assembly. The upper wavevector limit is set by the spatial resolution of the LTEM (~1 nm), giving $q_{xax} \approx 6\ \text{nm}^{-1}$.

The mean-squared amplitude $\langle |u_q|^2 \rangle$ was then computed over all frames to construct the experimental fluctuation spectrum. The experimental fluctuation spectrum was fitted to the theoretical fluctuation spectrum given by the following equation:

$$\langle |u_q|^2 \rangle = \frac{k_B T}{\kappa q^4 + \sigma q^2} \tag{S3}$$

where $\kappa$ and $\sigma$ represent the bending rigidity and interfacial tension. Separate fits were performed over low-q and high-q regimes to capture different elastic behaviours.

In the analysis, we assumed that the mean value of the Fourier amplitude is zero, corresponding to a spherically symmetric base structure. However, we observed non-zero values for $\langle u_q \rangle$,, indicating the presence of static, non-spherical contributions from the protein assembly. The static component is defined as the time-averaged contour computed over all N frames of the acquisition; beam-induced specimen drift in the lowest spatial-frequency modes is suppressed by global motion correction applied to the image series prior to contour extraction. To account for these contributions, we computed a corrected fluctuation spectrum by subtracting the static component $\left|\langle u_q \rangle\right|^2$ from the measured spectrum as shown in equation bellow:

$$\langle |u_q|^2 \rangle_{Corrected} = \langle |u_q|^2 \rangle - \left|\langle u_q \rangle\right|^2$$

(S4)

The corrected fluctuation spectrum was then fitted to:

$$\langle |u_q|^2 \rangle_{Corrected} = \frac{k_B T}{\kappa q^4 + \sigma q^2}$$

(S5)

## Section 2: Spectral Fitting Details

### 2.1 Mode Selection Criteria

The discrete mode set accessible from a contour of M uniformly sampled points spans $n = 0,1,2, \ldots, M/2$. The analysis retains only modes $n \geq 2$ (physical fluctuation modes): $n = 0$ corresponds to a uniform change in mean radius and $n = 1$ to a rigid shift of the centroid, neither of which is a thermal fluctuation.

### 2.2 Fitting Procedure and Uncertainty Estimation

The corrected fluctuation spectrum (Eq. S5) was fitted to Eq. S3 using non-linear least-squares optimization (SciPy, Levenberg-Marquardt algorithm). The crossover wavevector q* separating the interfacial-tension-dominated low-q regime from the bending-rigidity-dominated high-q regime was identified from the log-log fluctuation spectrum by inspecting the local slope: a slope approaching −2 identifies the tension-dominated region, and a slope approaching −4 identifies the bending-dominated region. Separate fits were then applied to the low-q ($q < q^*$) and high-q ($q^* < q \leq q_{xax}$, where $q_{xax} \approx 6\ \text{nm}^{-1}$ is set by the ~1 nm spatial resolution of the LTEM) portions of the corrected spectrum to extract $\sigma$ and $\kappa$, respectively. Uncertainties in $\kappa$ and $\sigma$ were taken as the $1\sigma$ confidence intervals from the covariance matrix returned by the fit.

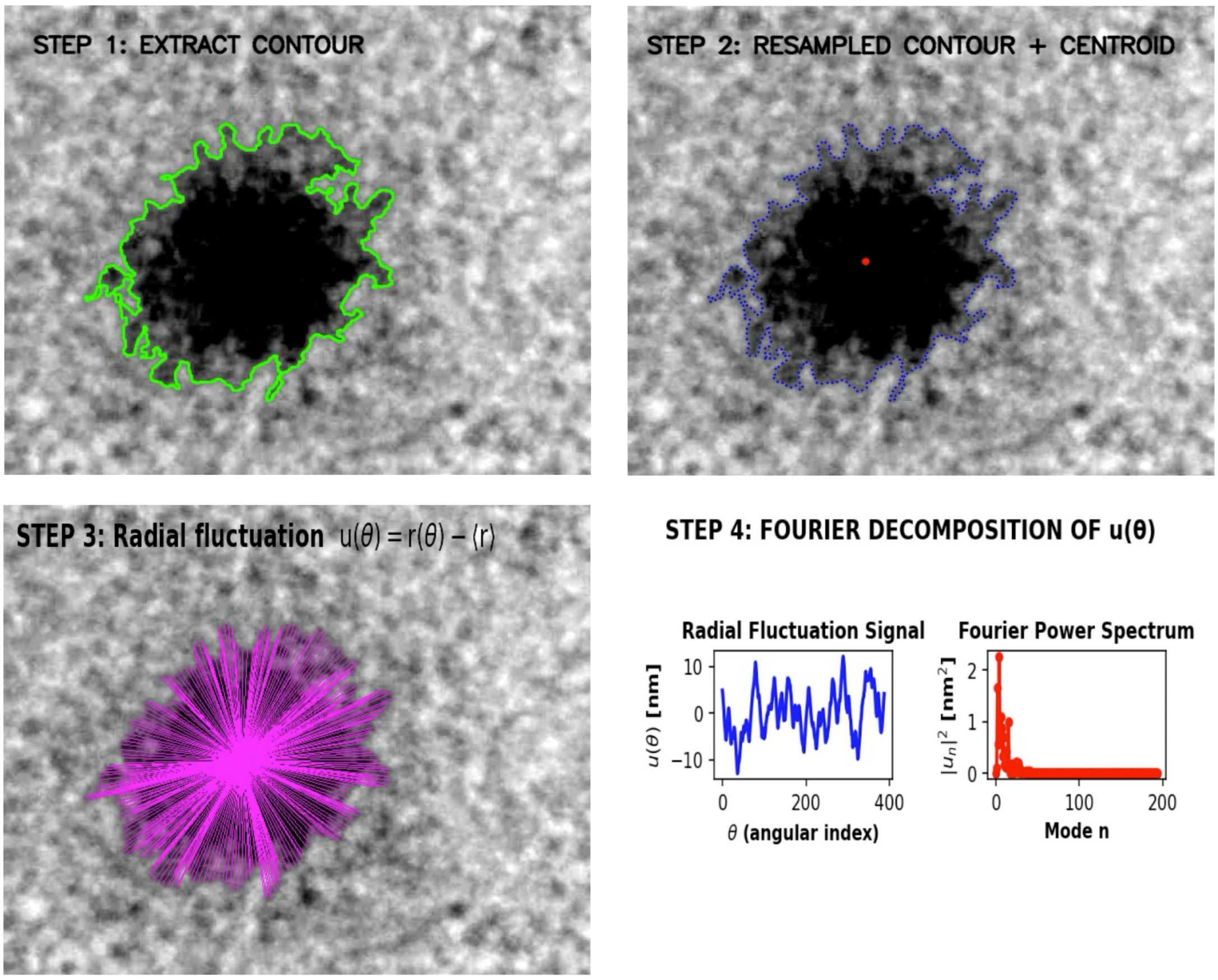

Figure S1: Schematic of workflow used to extract the fluctuations spectrum from the soft biopolymer. The mean-squared fluctuations were then computed over all frames of a video to construct experimental fluctuation spectrum.

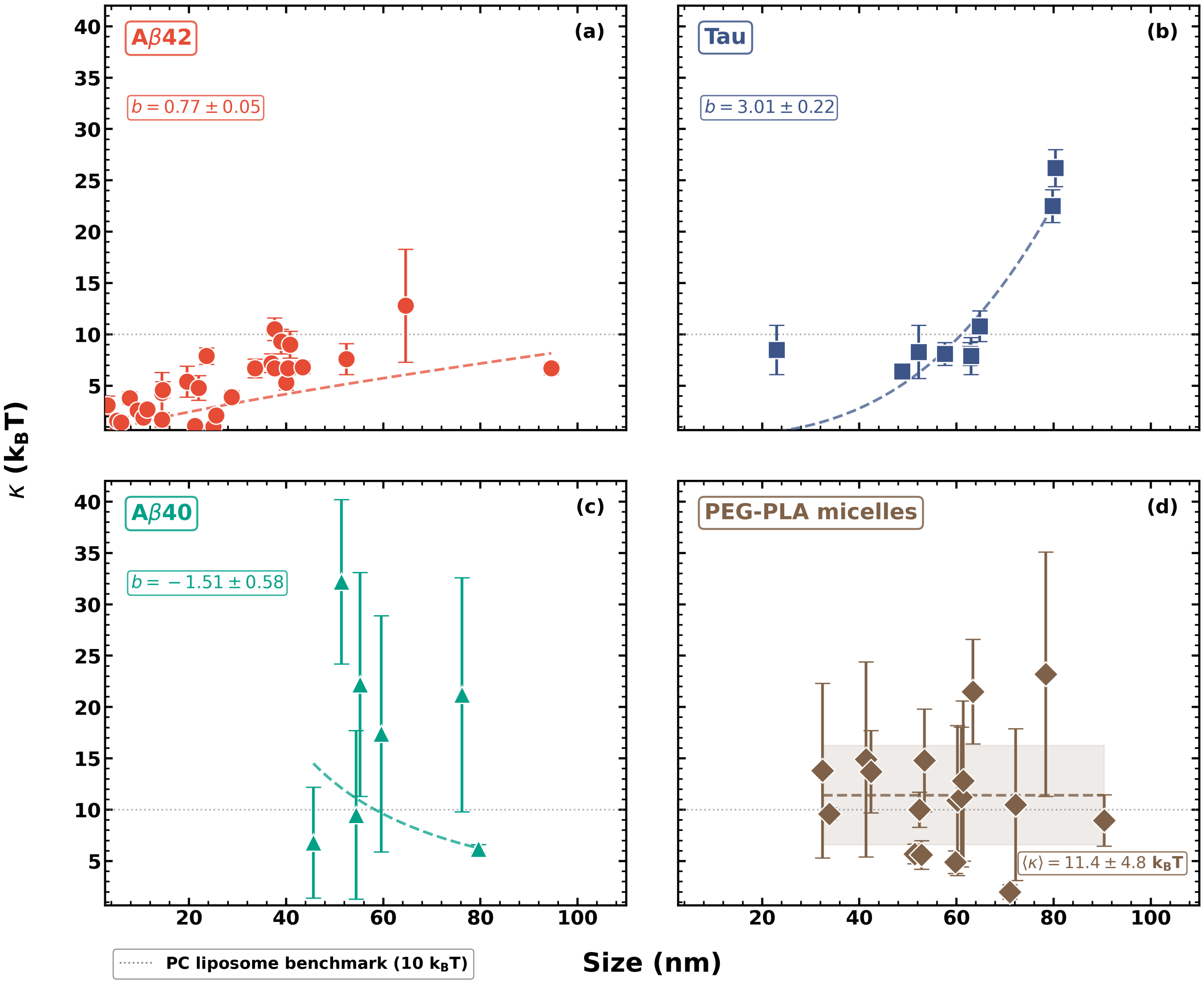

Figure S2: Variation of bending rigidity ($\kappa$) with diameter for (a) Aβ42, (b) tau, (c) Aβ40 oligomers, and (d) PEG-PLA micelles. The dashed line shows the power-law fit $k \sim d^b$ . The fits for tau and Aβ40 are omitted owing to the insufficient number of data points for reliable fitting. For PEG-PLA micelles the dashed line represents the mean bending rigidity (11.4 ± 4.8 $k_B$T) across all measured sizes.

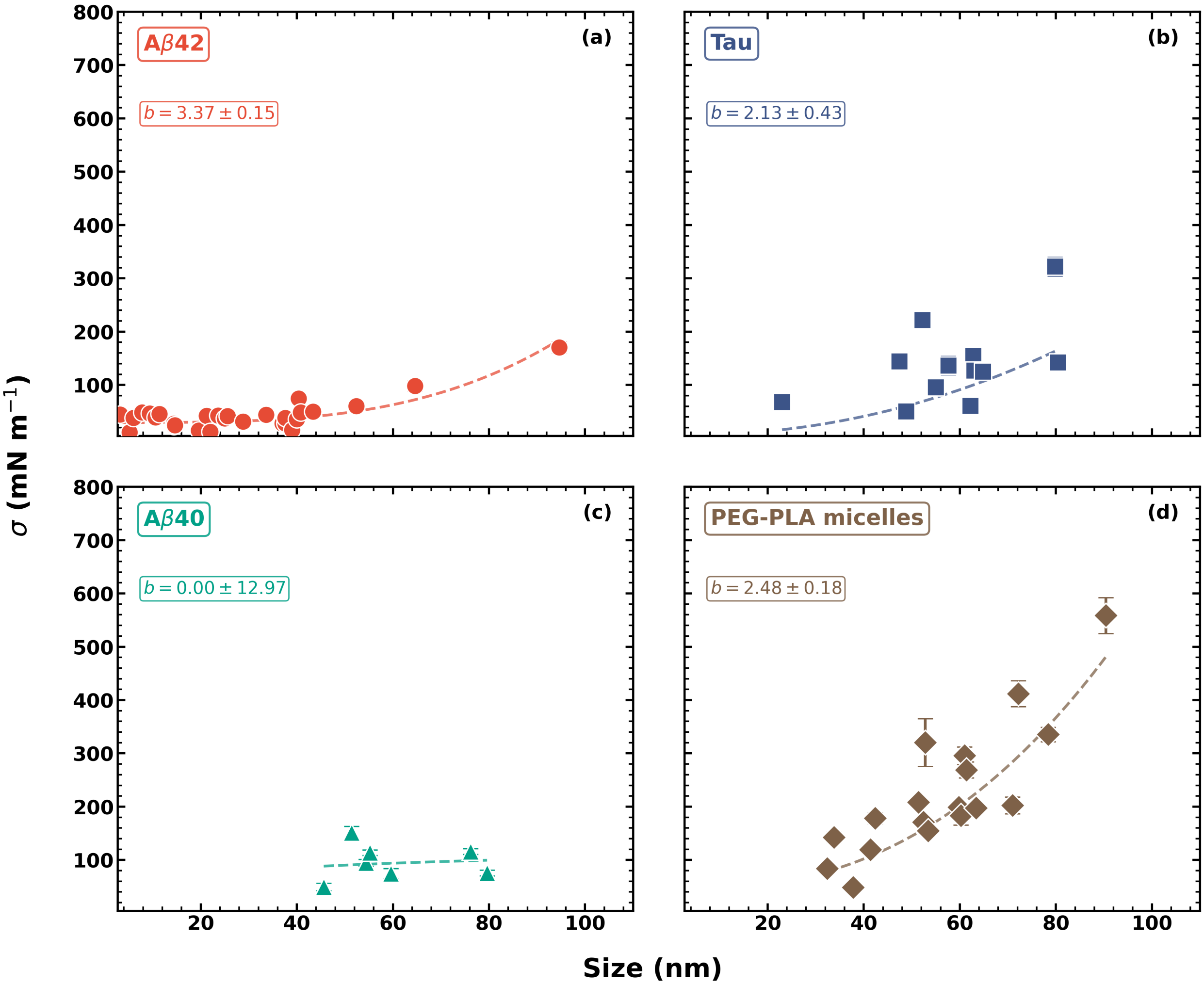

Figure S3: Variation of interfacial tension ($\sigma$) with diameter for (a) Aβ42, (b) tau, (c) Aβ40 oligomers, and (d) PEG-PLA micelles. The dashed line shows the power-law fit $\sigma \sim d^b$. Power-law fits for tau and Aβ40 are omitted owing to the insufficient number of data points for reliable fitting.

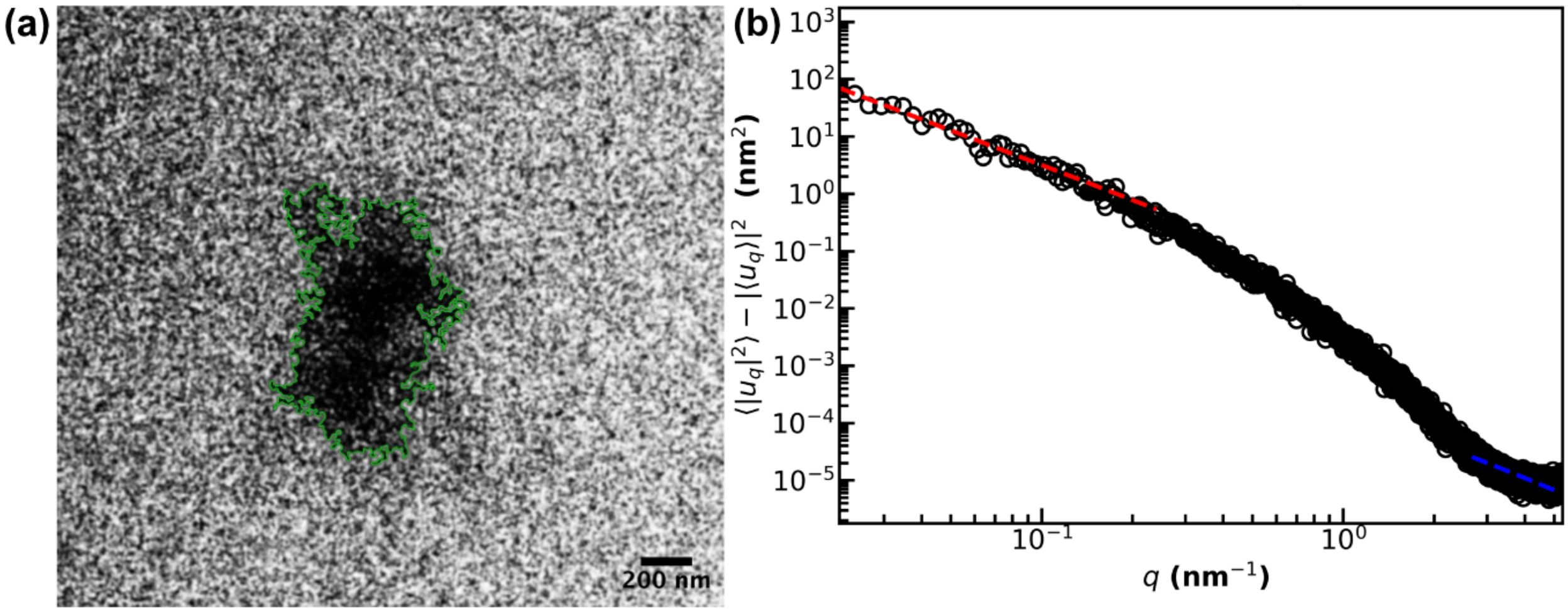

Figure S4: DOPC liposomes: (a) LTEM imaging for DOPC liposomes (b) Fluctuation spectrum obtained from the variation of interface as a function of wave vector (q) Note that the fitting with Eq. S5 in low q and high q region gives the bending rigidity of $26.2 \pm 9.0\ k_BT$ and an interfacial tension of $127 \pm 2.2\ \mathrm{mN/m}$.

## Thickness Map

To qualitatively assess the presence and spatial distribution of liquid within the liquid cell, we routinely acquire thickness maps at the end of each experimental session. A thickness map reports the relative specimen thickness expressed as $t/\lambda$, where $t$ is the local specimen thickness and $\lambda$ is the inelastic mean free path (IMFP) of the electrons. The IMFP is defined as the average distance an electron travels in a material before undergoing an inelastic scattering event, and is therefore sensitive to both the composition and thickness of the traversed medium. The relative thickness is derived from the electron energy-loss spectroscopy (EELS) spectrum according to $t/\lambda = \ln(I_t / I_0)$ where $I_t$ is the total integrated intensity of the EELS spectrum and $I_0$ is the intensity of the zero-loss peak (electrons that have not lost energy). Electrons traversing vacuum or ultrathin films exhibit a longer IMFP, whereas those passing through thicker aqueous layers undergo more frequent inelastic interactions, resulting in a shorter IMFP and a higher $t/\lambda$ value.

Figure S5 shows a colour-coded $t/\lambda$ map of the liquid cell comprising the top $Si_3N_4$ membrane, the aqueous solution (PBS with PC liposomes), and the bottom $Si_3N_4$ membrane. Although absolute thickness values require additional calibration, the map supports robust qualitative interpretation: blue regions correspond to areas of little or no liquid, while green-to-red regions indicate progressively thicker liquid layers. These observations confirm successful filling of the chip with aqueous solution and reveal regional variation in fluid distribution. The $t/\lambda$ map thus serves as a rapid diagnostic tool for verifying liquid loading and cell integrity prior to LTEM imaging.

LTEM imaging was performed in the thin-liquid regions of the cell, corresponding to the blue areas in the $t/\lambda$ map where the liquid layer is minimal. These regions are preferred for imaging as the reduced liquid thickness minimises electron scattering, improves signal quality, and enables clearer visualisation of nanoscale features.

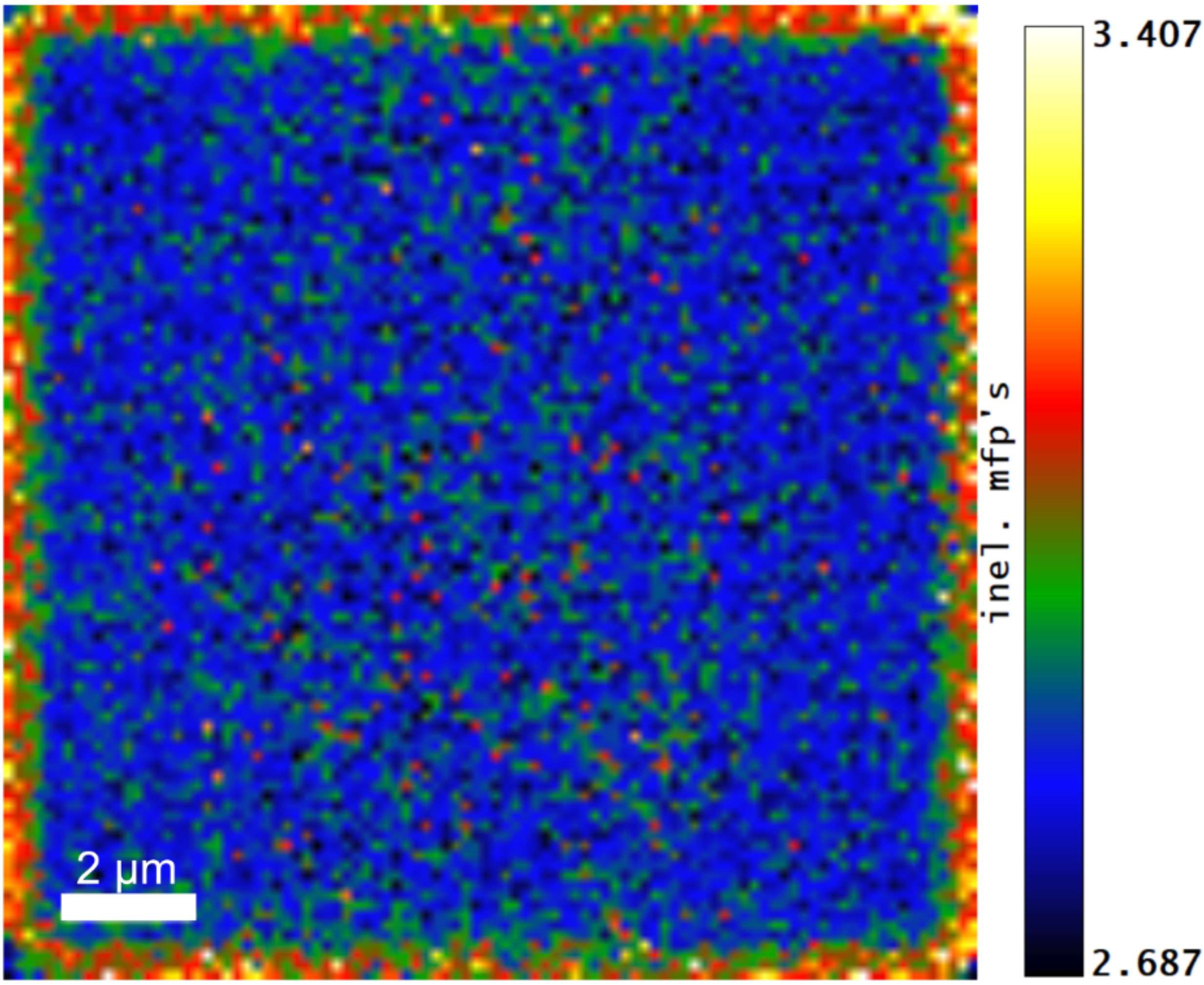

Figure S5: Micrographs of thickness maps for the liquid cell under different conditions. Mapping of inelastic mean free path (inel. mfp) of electrons on solution of PC liposomes in PBS

**Table S1.** Cumulative dose for LTEM videos.

| Video | Samples | Cumulative Dose (e-/$Å^2$) |
| --- | --- | --- |
| Video 1 | Aβ42 | 0.46 |
| Video 2 | Aβ40 | 9.50 |
| Video 3 | tau | 3.24 |
| Video 4 | PEG-PLA polymer micelle | 3.63 |
| Video 5 | PC Liposomes | 17.5 |
| Video 6 | Aβ42 Oligomer in solution | 0.46 |
| Video 7 | Aβ42 Oligomer in vicinity of Aβ42 Fibril | 7.06 |